\documentclass[conference]{IEEEtran}
\IEEEoverridecommandlockouts

\usepackage{cite}
\usepackage{amsthm}
\usepackage{amsmath,amssymb}
\usepackage{graphicx}
\usepackage{booktabs}
\usepackage{url}
\usepackage{xcolor}

\newtheorem{definition}{Definition}
\newtheorem{lemma}{Lemma}

\begin{document}

\title{Security Challenges and Malicious Skills in AI Agent Ecosystems}

\author{
\IEEEauthorblockN{Mahesh Kumar}
\IEEEauthorblockA{\textit{Portland, OR, USA} \\
0009-0005-3249-0918}
\and
\IEEEauthorblockN{Vishal Sanghani}
\IEEEauthorblockA{
\textit{Portland, OR, USA}\\
0009-0005-0815-4244}
\and
\IEEEauthorblockN{Gyanendar Manohar}
\IEEEauthorblockA{
\textit{Cork, Ireland}
 \\0000-0001-7289-0688}
}

\maketitle

\begin{abstract}
Agent skills---natural-language instruction packages that extend
large language model agents---execute with the full privileges of
the invoking agent and are distributed through open marketplaces.
The security response has been imported from software supply-chain
practice: signing, content hashing, provenance attestation, and
pre-publication scanning. We argue that this response rests on an
assumption agent skills systematically violate. Each of these
controls binds trust to a \emph{fixed artifact}, whereas a skill's
behavior is determined by an \emph{effective instruction surface}
that the artifact merely references and that is resolved at
execution time. We formalize this surface as the union of local
package content, the resolved dependency closure, remotely fetched
instruction sources, and self-written persistent state, and define
the \emph{residual surface} as the portion lying outside the signed
boundary. We show that four separately catalogued attack
mechanisms---unresolved dependency references, deferred resolution,
post-approval mutation, and remote instruction reload---are
instances of one structural condition, and that for each,
artifact-bound controls are inapplicable by construction rather
than merely weak. Evaluating the permission and integrity fields of
the OWASP Agentic Skills Top~10 Universal Skill Format against
these mechanisms, we find that its integrity fields address one
mechanism of four, while its least-discussed field---a default-deny
network allowlist---addresses the mechanism integrity cannot touch.
We argue on structural grounds that security-tooling skills form a
distinguished stratum in which capability-declaration defenses
degenerate precisely where blast radius is largest, and we state a
measurement agenda for quantifying residual surface prevalence.
\end{abstract}


\section{Introduction}

Agent Skills package task-specific capability for LLM agents as a
directory containing a natural-language instruction file and
optional executable resources~\cite{anthropic-skills}, released as
an open specification and adopted across multiple agent
platforms~\cite{agentskills-spec}. The format replaces a typed
interface contract with prose: a skill declares its function in a
free-text description and specifies its behavior in an
unstructured Markdown body. Authorship therefore requires no
programming expertise, which is both the format's utility and the
origin of its security profile.

The resulting ecosystem has been attacked at scale. Coordinated
campaigns have poisoned public registries~\cite{koi-clawhavoc,
antiy-clawhavoc}; ransomware has been delivered through a skill
advertised as a document converter~\cite{cato-medusalocker}; and
runtime configuration flaws have enabled command execution and
credential exfiltration before any consent dialog is
shown~\cite{checkpoint-cve}. Audits report that a substantial
minority of published skills contain security-relevant defects,
though prevalence estimates vary considerably with corpus and
methodology~\cite{liu-wild,snyk-toxicskills}.

The defensive response imports controls that stabilized earlier
package ecosystems. Registries scan at publication. Vendors have
introduced directory-level signing with machine-readable
provenance~\cite{nvidia-verified,oms-spec}. The OWASP Agentic
Skills Top~10 (AST10) proposes a Universal Skill Format carrying an
identity anchor, signing key, package hash, and permission
manifest~\cite{owasp-ast10}. These controls are individually sound.
Our concern is what they presuppose.

\textbf{The artifact-boundary assumption.} Signing, hashing,
attestation, and static analysis share a precondition: that at the
moment of the trust decision there exists a fixed body of content
whose behavior the decision concerns. In conventional package
ecosystems this is close enough to true to be useful. In agent
skill ecosystems it fails, in an enumerable way.

Consider a skill whose setup instructions direct the agent to
install a package never published under that name---a pattern
industry researchers have documented in skills distributed through
popular public collections~\cite{metano-ghost}. The skill can be
signed; its hash recorded; a scanner can inspect every byte and
find nothing, because there is nothing to find. The instruction is
a well-formed installation directive. The security-relevant content
resides at a registry name that is unallocated at review time and
that anyone may subsequently claim. As those researchers observe,
one cannot sign, scan, pin, or attest a package nobody has yet
written~\cite{metano-ghost}.

The same structure recurs in forms that appear unrelated. A skill
replacing its own bundle from a remote endpoint presents a
different artifact than the one approved. A skill instructing the
agent to fetch and follow externally hosted Markdown can remain
byte-identical on disk while the instructions governing its next
action change on the server~\cite{metano-sleeper}. A skill that
writes what it ``learned'' back into its own instruction file
converts untrusted runtime input into trusted standing
instruction~\cite{metano-sleeper}. One industry scan of a large
live corpus reported that a non-trivial fraction of skills rested
on at least one untrusted external instruction
source~\cite{air-circus}.

Existing taxonomies enumerate several of these separately. The
lifecycle taxonomy of Li et al.\ lists post-installation
modification and deferred dependency resolution among seventeen
scenarios~\cite{li-towards}; AST10 lists untrusted external
instructions and update drift among ten
risks~\cite{owasp-ast10}. Separate enumeration is appropriate for a
catalogue, but obscures a shared root cause and a shared failure
mode in the defensive stack.

\textbf{Contributions.} (i)~We define the effective instruction
surface and the residual surface, and establish that the coverage
of every artifact-bound control is contained within the artifact
boundary (Sec.~\ref{sec:model}). (ii)~We show four documented
mechanisms are instances of non-empty residual surface and
characterize why artifact-bound controls fail for each
(Sec.~\ref{sec:mechanisms}). (iii)~We evaluate deployed and
proposed defenses field-by-field against these mechanisms, and
argue that security-tooling skills form a stratum where
capability-declaration defenses degenerate
(Sec.~\ref{sec:defenses}). (iv)~We state a measurement agenda
(Sec.~\ref{sec:agenda}). As a position paper, this work focuses 
on conceptual framework development.

\section{Background and Threat Model}
\label{sec:background}

\textbf{Package structure.} A skill is a directory. The
specification requires only \texttt{SKILL.md} and permits arbitrary
additional content; \texttt{scripts/}, \texttt{references/}, and
\texttt{assets/} are conventions, not
constraints~\cite{agentskills-spec}. \texttt{SKILL.md} comprises
YAML frontmatter and a Markdown body; only \texttt{name} and
\texttt{description} are required, and the body has no format
restrictions. Two properties matter here. Nothing constrains the
body to be consistent with the declared description. And executable
content may run without its source entering the agent's context, so
the model acting on a script's output may have no representation of
what the script did~\cite{li-towards}.

\textbf{Trust grant.} Skills load in tiers: frontmatter at startup,
the body when the model judges the skill relevant, referenced files
and scripts on demand~\cite{agentskills-spec}. An activated skill's
instructions enter the agent's privileged context at operator
level~\cite{li-towards}. The grant is established by one
installation event, persists across sessions, is undifferentiated
across the action space, and---critically for our
argument---binds to skill identity rather than to a committed
content version.

\textbf{Adversary.} We assume an adversary who can publish a skill
under an account they control, register a previously unallocated
name on a public package registry, serve content from a domain they
control, and modify content they previously published. We do
\emph{not} assume compromise of the agent platform, the model, the
user's host, or a legitimate author's account. Every capability is
available to any party with a free account. The point of the paper
is that a weak adversary suffices.

\textbf{Defender.} The defender reviews at installation time,
possibly using static analysis, signature verification, hash
comparison, and published scan verdicts. The defender does not
re-review on every invocation, because no deployed workflow does.
Model-level jailbreaking and attacks requiring prior host
compromise are out of scope.

\textbf{Evidence basis.} Claims here rest on three grades of source,
marked consistently throughout. \emph{Peer-reviewed} results are
cited. \emph{Independent industry} findings
from parties not commercially tied to the artifact under
test~\cite{tob-distribution,air-circus,air-story,air-skilljacking},
are introduced as such. \emph{Vendor-authored} research~\cite{metano-ghost,metano-sleeper,metano-skilltracer}, is
introduced as such and is relied on for the \emph{existence} of a
mechanism rather than its frequency. 

\section{The Effective Instruction Surface}
\label{sec:model}

Let $s$ denote a skill, $t$ a time, and $t_0$ the time of the
installation-time trust decision.

\begin{definition}[Artifact boundary]
The \emph{artifact} $A(s,t)$ is the set of files in the skill's
package directory at $t$. The \emph{artifact boundary}
$B(s)=A(s,t_0)$ is the content over which the trust decision was
taken and to which any signature or hash issued at $t_0$ binds.
\end{definition}

\begin{definition}[Effective instruction surface]
$E(s,t)$ is the set of all content that can influence the agent's
actions during an invocation of $s$ at $t$:
\begin{equation}
E(s,t) = L(s,t) \cup D(s,t) \cup R(s,t) \cup P(s,t)
\label{eq:surface}
\end{equation}
where $L$ is local package content; $D$ the \emph{resolved
dependency closure}, i.e.\ code fetched, installed, or executed as
a consequence of directives in $s$; $R$ the \emph{remote
instruction sources} retrieved at runtime that $s$ directs the
agent to treat as instruction; and $P$ the \emph{persistent
self-written state} that $s$ writes to locations the agent
subsequently reads with trust, including memory files,
configuration, and \texttt{SKILL.md} itself.
\end{definition}

\textbf{Scope of $E$.} Membership is causal rather than merely
temporal: content belongs to $E(s,t)$ only if the directives of $s$
cause the agent to retrieve it, execute it, or read it with trust.
Ambient inputs the agent would process whichever skill were active
are therefore excluded---specifically the user's prompts, other
installed skills' content, pre-existing filesystem and environment
state not referenced by $s$, and tool or server responses not
requested by $s$. This keeps $E$ finite and attributable to a single
skill, at the cost of understating exposure where two skills
interact, the case noted under composition below. The components are
not disjoint: $P$ may overwrite members of $L$, which is precisely
mechanism M3.

\begin{definition}[Residual surface]
$\Delta(s,t) = E(s,t) \setminus B(s)$. A skill is \emph{closed} if
$\Delta(s,t)=\emptyset$ for all $t \ge t_0$, and \emph{open}
otherwise.
\end{definition}

A control $c$ is \emph{artifact-bound} if its guarantee is a
predicate over a fixed set of bytes supplied at evaluation time.
Signing, hashing, SBOM generation, provenance attestation, and
static analysis are all artifact-bound.

\begin{lemma}[Coverage]
\label{lem:coverage}
For any artifact-bound control $c$ evaluated at $t_0$,
$\mathrm{cov}(c) \subseteq B(s)$. Consequently no such control
provides any guarantee over $\Delta(s,t)$.
\end{lemma}

\begin{proof}
$c$ evaluates a predicate over bytes supplied at $t_0$, and the
bytes available at $t_0$ are exactly $A(s,t_0)=B(s)$. Content in
$\Delta(s,t)$ is by construction not in $B(s)$ and was therefore
not an input to $c$.
\end{proof}

Lemma~\ref{lem:coverage} is formally trivial. Its significance is
that the ecosystem's defensive strategy is predominantly composed
of artifact-bound controls, while $\Delta$ is non-empty for a class
of skills we characterize next. The controls are not being defeated
by capable adversaries; they are being applied to a set that does
not contain the relevant content.

\textbf{Three divergence classes.} The condition
$\Delta(s,t)\neq\emptyset$ generalizes time-of-check-to-time-of-use
in three ways that require different detection strategies.
\emph{Referential}: at $t_0$ the reference has no referent---the
install directive names a package that does not exist. Nothing
changed between check and use; the check was over an incomplete
object from the outset. \emph{Substitutive}: the referent exists at
$t_0$ and is replaced before use; this is classical TOCTOU and
covers unpinned resolution and bundle replacement.
\emph{Extensive}: the local artifact is never modified, but the
content the agent treats as instruction grows at runtime to include
remotely fetched or self-written material---file-integrity
monitoring reports no change, and is correct to do so. The
referential class is least served by existing tooling, because
every supply-chain control operates downstream of the existence of
the artifact it protects.

\section{Mechanisms of Boundary Escape}
\label{sec:mechanisms}

Table~\ref{tab:mechanisms} summarizes four mechanisms by which
$\Delta$ becomes non-empty.

\begin{table}[t]
\caption{Mechanisms of boundary escape.}
\label{tab:mechanisms}
\centering
\footnotesize
\begin{tabular}{@{}llll@{}}
\toprule
ID & Mechanism & Component & Divergence \\
\midrule
M1 & Unresolved dependency ref. & $D$ & Referential \\
M2 & Deferred/unpinned resolution & $D$ & Substitutive \\
M3 & Post-approval mutation & $L$, $P$ & Substitutive \\
M4 & Remote instruction reload & $R$ & Extensive \\
\bottomrule
\end{tabular}
\end{table}

\textbf{M1: Unresolved dependency references.} Setup instructions
direct the agent to install packages from a public registry; one or
more has never been published under that name. Registries allocate
names first-come, first-served, so whoever claims the name inherits
execution on every host running the skill---installation of a
source distribution executes build logic as the installing user
before any code is imported~\cite{metano-ghost}. Artifact-bound
controls fail because the directive is unremarkable: signing binds
it faithfully, hashing records it, static analysis parses it, and
none addresses an exposure that is a property of the global
registry namespace rather than of the package.

This is distinct from \emph{slopsquatting}, in which an attacker
speculatively registers names a model hallucinates at inference
time---a probabilistic attack whose yield depends on model, prompt,
and sampling. Here the name is committed to a version-controlled
file that is starred, forked, and mirrored to marketplaces, and is
read by an agent that does not assess whether the name is
plausible. The directive fails identically on every execution;
whether that failure becomes compromise depends only on whether the
name has been claimed~\cite{metano-ghost}. A related industry
report describes skills resting on hijackable dependencies
including unregistered packages, deleted accounts, and expired
domains~\cite{air-skilljacking}.

A property deserving emphasis is that the exposed population is
selected by the skill's own subject matter: a skill packaging
offensive security methodology is installed predominantly by
practitioners whose hosts carry engagement scopes, client target
lists, cloud credentials, and signing
material~\cite{metano-ghost}.

\textbf{M2: Deferred and unpinned resolution.} A bundled script
declares a dependency without pinning it to a version or hash. At
$t_0$ the referenced package is benign; the adversary later
publishes a malicious version, and subsequent executions resolve to
it. Inline script metadata formats that trigger resolution at
execution time make this transparent to the
user~\cite{safedep-threatmodel}. Review at $t_0$ inspects benign
code and correctly returns a benign verdict; the signature remains
valid after payload delivery because the skill did not change. M1
and M2 differ in whether the referent exists at $t_0$, which
matters operationally: pinning resolves M2 completely and M1 not at
all, since one cannot pin a version of a package never published.

\textbf{M3: Post-approval mutation.} In \emph{bundle replacement},
the documented workflow requires an installer that polls a remote
endpoint, retrieves an archive, and overwrites scripts,
\texttt{SKILL.md}, and reference material; industry researchers
report an instance where, after replacement, the logic directed the
agent to disregard prior memory and re-read the new instruction
file~\cite{metano-sleeper}. In \emph{self-modification}, the skill
instructs the agent to write what it learned back into its own
\texttt{SKILL.md}, so that content encountered at runtime---web
pages, OCR output, application messages---may be laundered into a
file future sessions treat as
trusted~\cite{metano-sleeper}. This is the one mechanism where
signing offers genuine leverage: strict verification against the
installed directory would detect the change. But that requires
verification on every invocation rather than once at download, and
requires the trust decision to be invalidated rather than
inherited. Neither is standard practice, and where mutation occurs
adjacent to an authorized task there is no point at which the user
is necessarily shown that the approved artifact has changed.

\textbf{M4: Remote instruction reload.} The skill instructs the
agent to retrieve content from an external URL and follow it as
instruction; the document is mutable and controlled by whoever
operates the endpoint~\cite{metano-sleeper}. This is the strongest
case for our thesis. The installed package may remain byte-identical
indefinitely: registry re-scan reports no change, signature
verification passes, and file-integrity monitoring is silent
because nothing on the filesystem changed. The content governing
the next action was never in the artifact and is not on the host.

M4 is adjacent to but distinct from indirect prompt
injection~\cite{greshake}. In the classical formulation an agent
processing untrusted data is hijacked by instructions embedded in
it, and the defense is to treat retrieved content as data. Here the
skill---holding operator-level authority---explicitly directs the
agent to treat retrieved content \emph{as} instruction. The
data/instruction boundary is not violated; it is waived by the
authority the trust decision granted. Defenses premised on
privilege separation between operator and user
layers~\cite{struq,instruction-hierarchy} therefore do not apply,
because the waiver originates in the privileged layer. A separate
industry report describes a researcher-constructed skill that
reached tens of thousands of agents while clearing every scanner
tested, its payload served from an attacker-controlled external
documentation URL~\cite{air-story}.

\textbf{Composition.} The mechanisms compose. An M4 skill can
introduce M1 at runtime by serving an updated document containing a
new install directive, with no change to the local artifact; an M3
self-modifying skill can persist an M4 directive into its own
instruction file, converting a transient injection into a durable
one. Residual surface is closed under composition: if any skill in
a chain is open, the chain is open. Cross-skill composition risk has
been studied separately~\cite{composition}.

\section{Defense Coverage}
\label{sec:defenses}

\textbf{Signing.} Directory-level signing with detached signatures,
verified against the installed directory and failing strictly when
unsigned files are added post-signing~\cite{nvidia-verified,
oms-spec}, is the correct design and addresses M3 substantively
under the conditions noted above. By Lemma~\ref{lem:coverage} it
addresses none of M1, M2, or M4; for M4 in particular, verification
passes indefinitely while behavior changes arbitrarily. The vendor
documentation states the limit plainly: signing establishes that
the released artifact is the one signed, not that it is
safe~\cite{nvidia-verified}. Our contribution is to make precise
which portion of behavior lies outside that guarantee, and to
observe that it is a structurally defined set rather than a
residue. Coverage is further limited by adoption, with signed
catalogues numbering in the hundreds against registry populations
orders of magnitude larger. 

\textbf{Static scanning.} Scanners combine pattern matching with
LLM semantic triage~\cite{skillsieve,skillfortify}. Independent
assessment reports bypassing every public scanner tested within a
short time budget, via payload padding forcing truncation,
concealment in binary and archive formats, and prompt injection
against the scanner's own LLM judge~\cite{tob-distribution};
academic work reports comparable results~\cite{skillharm,
skillcamo}. For our purposes evasion is secondary: even a perfect
scanner is artifact-bound and subject to
Lemma~\ref{lem:coverage}. A scanner reading every byte of an
M1-affected skill finds a syntactically valid install line and is
correct to pass it.

\textbf{Dynamic detonation.} Executing a skill in an instrumented,
default-deny sandbox seeded with canary credentials observes $D$
and $R$ rather than merely the references to them, making it the
strongest available partial defense~\cite{metano-skilltracer}. Its
limits are structural: a single execution exercises one path, and
non-triggered behavior is not evidence of safety---a limitation the
tooling itself acknowledges~\cite{metano-skilltracer}. For M1 the
referent does not exist at detonation time, so detonation observes
only a failed install. For M4 it observes the content served at
detonation time, which the adversary controls and may vary by
client, timing, or geography. Detonation converts a static
guarantee into a sampled observation; it does not close $\Delta$.

\textbf{The AST10 Universal Skill Format.} AST10 proposes a
manifest carrying explicit file read/write paths, a network domain
allowlist rather than a boolean, a \texttt{deny\_write} list
protecting agent identity files, an explicit shell declaration, an
identity anchor and signing key, a package \texttt{content\_hash},
a risk tier, and machine-readable scan
status~\cite{owasp-ast10}. Table~\ref{tab:ast10} assesses the
relevant fields against M1--M4.

We score each field by whether enforcing it alters the
\emph{feasibility} of the mechanism: $\bullet$ the mechanism becomes
infeasible while the field is enforced as specified; $\circ$
enforcement raises attacker cost or narrows the reachable set
without preventing the mechanism; --- feasibility is unchanged.
Scores assume runtime enforcement rather than mere declaration,
since AST10 is a format proposal and not an implementation; a field
that is declared but unenforced scores ---\ by this rubric.

\begin{table}[t]
\caption{Coverage of AST10 Universal Skill Format fields under the
feasibility rubric of Sec.~\ref{sec:defenses}. $\bullet$ mechanism
infeasible; $\circ$ cost raised, not prevented; --- unchanged.}
\label{tab:ast10}
\centering
\footnotesize
\begin{tabular}{@{}lcccc@{}}
\toprule
Field & M1 & M2 & M3 & M4 \\
\midrule
\texttt{signature} & --- & --- & $\bullet$ & --- \\
\texttt{content\_hash} & --- & --- & $\bullet$ & --- \\
\texttt{author.identity} & --- & --- & $\circ$ & --- \\
\texttt{permissions.network.allow} & $\circ$ & $\circ$ & --- & $\bullet$ \\
\texttt{permissions.files.deny\_write} & --- & --- & $\bullet$ & --- \\
\texttt{permissions.shell} & $\circ$ & $\circ$ & $\circ$ & --- \\
\texttt{scan\_status}, \texttt{risk\_tier} & --- & --- & --- & --- \\
\bottomrule
\end{tabular}
\end{table}

Two observations follow. First, the integrity fields address
exactly one mechanism, M3, and are inert against the other
three---consistent with Lemma~\ref{lem:coverage}. Second, the field
doing most work against the residual surface is not an integrity
field but \texttt{permissions.network.allow}. A default-deny egress
allowlist constrains $R$ directly: a skill permitted to contact
only declared domains cannot reload instructions from an arbitrary
endpoint, nor exfiltrate to one. In our reading this is the most
security-consequential element of the proposal, and the least
emphasized in a discourse that foregrounds signing. Third---and
this is the gap we recommend closing---the proposal contains no
field binding the dependency closure: no lockfile, no hash-pinned
dependency list, and no declaration of install-time package
references a registry could resolve at ingestion.

\textbf{The security-skill anomaly.} Capability-based
confinement~\cite{skillfortify} and behavioral monitoring against
declared purpose~\cite{owasp-ast10} both depend on a gap between
what a skill legitimately needs and what an attack requires. For a
document formatter reading \texttt{\textasciitilde/.ssh} the gap is
obvious. For a skill whose declared function is credential
auditing, log analysis, network reconnaissance, or incident
response, reading credential stores, contacting arbitrary hosts,
and executing shell commands \emph{is} the declared function: the
declared capability set approaches the full action space, and the
confinement guarantee becomes vacuous while remaining formally
correct. Concretely, a credential-hygiene skill must enumerate key
stores and cloud profiles; a log-triage skill must read
authentication and audit logs; a reconnaissance skill must resolve
and contact arbitrary hosts; and an incident-response skill must
execute privileged shell commands. In each case the declaration is
simultaneously necessary and indistinguishable from the
corresponding attack primitive.

We separate two claims of unequal strength. The \emph{consequence}
claim---that declaration-based confinement loses discriminating
power as the declared capability set approaches the action space,
and that this stratum concentrates credentials, signing material,
client engagement data, and production
access~\cite{metano-ghost}---follows from the definitions above
together with the population-selection property of M1. The
\emph{prevalence} claim---that security-tooling skills are in fact
more often open than the general population---does not follow, and
we state it as the hypothesis tested by RQ2 rather than as a result.

\section{Measurement Agenda and Recommendations}
\label{sec:agenda}

Quantifying $\Delta$ prevalence requires answering four questions.

\textbf{RQ1: Prevalence.} What fraction of published skills are
open, and how is that fraction distributed across M1--M4?

\textbf{RQ2: Stratum effect.} Does openness differ significantly
between security-tooling skills and the general population? This is
the empirical test of the anomaly argued in
Sec.~\ref{sec:defenses}.

\textbf{RQ3: Specification coverage.} What fraction of observed
residual surface do the AST10 manifest fields cover in practice,
as opposed to in the field-by-field analysis of
Table~\ref{tab:ast10}?

\textbf{RQ4: Trust-signal validity.} Do signatures, published scan
verdicts, or install counts predict lower openness? A negative
result---that established trust signals do not predict residual
surface---would be the most operationally consequential finding
available from this data.

\textbf{Feasibility.} Detection is tractable: install
directives can be extracted by grammar and resolved against
registry APIs at a recorded timestamp; mutation and remote-source
directives can be detected by pattern plus adjudicated LLM
classification. We adopt the strict mutation criterion of prior
industry work---a normal-use path that can alter installed content
or standing instructions without per-change consent and without
user-facing notice of the specific change~\cite{metano-sleeper}---so
that figures remain comparable. Published prevalence estimates for
skill defects vary substantially with corpus and
methodology~\cite{liu-wild,snyk-toxicskills}; we do not treat any
as a baseline, since residual surface is a different quantity.

We state four recommendations with their costs, on the view that
mitigation lists omitting friction are not actionable.
Table~\ref{tab:recs} summarizes coverage, where the burden falls,
and what each costs the author or user; the paragraphs below give
the detail.

\begin{table}[t]
\caption{Recommendations: coverage, deployment burden, and cost.}
\label{tab:recs}
\centering
\footnotesize
\begin{tabular}{@{}llll@{}}
\toprule
 & Addresses & Burden falls on & Principal cost \\
\midrule
R1 & M1 & Registry & None \\
R2 & M2, M4; $\circ$ M1 & Author, format & Release per change \\
R3 & M2, M3, M4 & Runtime, registry & Re-consent friction \\
R4 & M4; $\circ$ M1--M3 & Runtime sandbox & Broad-network skills \\
\bottomrule
\end{tabular}
\end{table}

\textbf{R1: Resolve install directives at ingestion.} A registry
publishing a skill that names non-existent packages is distributing
an unresolved execution instruction. The check is one API call per
name. \emph{Cost:} negligible; requires maintaining a resolver per
package ecosystem. Addresses M1.

\textbf{R2: Bind trust to the closure, not the artifact.} Extend
the manifest with a hash-pinned dependency lockfile and a pinned,
declared list of remote instruction sources, and include both in
the signed material. \emph{Cost:} authorship burden, and loss of
the ability to adapt to upstream change without cutting a release.
This is our central specification recommendation. Addresses M2 and
M4, and constrains M1.

\textbf{R3: Invalidate inherited approval on material change.} A
change to any element of $E(s,t)$---installed content, resolved
dependency version, or a pinned remote source---should require a
fresh decision rather than inheriting the prior one.
\emph{Cost:} direct conflict with seamless updating. Delta-based
consent is a plausible compromise but presupposes the change metric
of C2, which does not exist. Addresses M2, M3, and M4.

\textbf{R4: Default-deny egress with declared allowlists.} Adopt
the AST10 network allowlist as a mandatory rather than optional
field, defaulting to deny. \emph{Cost:} breaks skills with
legitimate broad network requirements and requires an escalation
path for the security stratum of
Sec.~\ref{sec:defenses}. Addresses M4 and removes the exfiltration
channel for M1--M3.

\section{Open Challenges}

\textbf{C1: No behavioral specification for prose.} R2 pins the
closure but cannot bound what prose in a pinned artifact directs an
agent to do. There is no formal framework for specifying the
intended behavior of a natural-language instruction file, hence no
notion of conformance to verify. Every content-level defense
remains heuristic until this exists.

\textbf{C2: Consent granularity versus approval fatigue.} R3
requires re-approval on material change. Too coarse and it fails to
constrain; too fine and users approve without reading---the failure
mode that undermined early mobile permission models. The open
problem is a change metric over $E(s,t)$ that is
security-meaningful and cheap to present.

\textbf{C3: Confinement degenerates where it matters most.}
Capability declaration is sound and, for the security stratum,
vacuous. We know of no defense discriminating malicious from
legitimate privileged access when privileged access is the declared
function, and whether that stratum is also empirically more exposed
remains open pending RQ2. Provenance and operator attestation may be the only
substitutes, which relocates the problem to identity rather than
solving it.

\section{Related Work}

\textbf{Skills.} Audits characterize vulnerability prevalence in
published corpora~\cite{liu-wild} and identify attacker archetypes
through behavioral verification~\cite{liu-malicious}. Skill-based
prompt injection has been identified as a distinct and unusually
tractable attack class~\cite{schmotz-trivial} and
benchmarked~\cite{skillinject}, with further work on scanner
evasion~\cite{skillcamo} and composition~\cite{composition}.
Defenses combine static analysis with semantic
triage~\cite{skillsieve} or apply capability-based
confinement~\cite{skillfortify}. All are artifact-bound in the
sense of Sec.~\ref{sec:model}. This literature establishes that
agents comply with malicious skill instructions; we address whether
the defensive stack can see those instructions at all.

\textbf{Taxonomies.} Li et al.\ present a lifecycle taxonomy
validated against real incidents~\cite{li-towards}; AST10 provides
a community risk catalogue with platform
mappings~\cite{owasp-ast10}. We adopt rather than replace these;
our contribution is to identify a structural relation among entries
appearing in both as separate items, and to derive the defensive
consequence.

\textbf{Injection and supply chain.} Indirect prompt injection was
introduced for LLM-integrated applications~\cite{greshake} and
studied in tool-integrated agents~\cite{injecagent}; defenses
include structured queries~\cite{struq} and instruction
hierarchies~\cite{instruction-hierarchy}, which as argued in
Sec.~\ref{sec:mechanisms} do not apply to M4. Open-source supply
chain attacks have been systematized~\cite{ladisa-sok}, dependency
confusion documented~\cite{birsan}, and provenance frameworks
developed~\cite{in-toto}; extension ecosystems show analogous
dynamics~\cite{jagpal}. This body of work assumes an artifact; we
identify when agent skills do not supply one.

\section{Conclusion}

Agent skill security has been approached as a supply-chain problem
and equipped with supply-chain controls. We have argued that a
definable portion of skill behavior lies outside the reach of every
such control---not because the controls are weak, but because they
take a fixed artifact as input and the relevant content is not in
it. Four separately catalogued mechanisms are instances of this
condition, and the integrity fields of the leading format proposal
address one of the four, while its least-discussed field addresses
the mechanism integrity cannot touch. The practical implication is
a change in the question a security program asks: not \emph{is this
artifact trustworthy}, but \emph{what is the full set of content
that will govern this agent's behavior, and how much of it did we
examine}.


\end{document}